# Structured light reverses optical activity through control of dichroic scattering

Paula L. Lalaguna[1],*, Shun Hashiyada[2],* Kayn A. Forbes[3],*, Niclas Westerberg[4,5], Jörg B. Götte[4,6,7], Stephen M. Barnett[4], Yoshito Y. Tanaka[2],*, and Malcolm Kadodwala[1]*

1 School of Chemistry, University of Glasgow, United Kingdom

2 Research Institute for Electronic Science, Hokkaido University, Japan

3 School of Chemistry, University of East Anglia, United Kingdom

4 School of Physics and Astronomy, University of Glasgow, United Kingdom

5 SUPA, Institute of Photonics and Quantum Sciences, Heriot-Watt University, Edinburgh, United Kingdom

6 Max Planck Institute for the Physics of Complex Systems, Germany

7 Leibniz Universität Hannover, Germany

* Corresponding authors: Paula.LabordaLalaguna@glasgow.ac.uk, K.Forbes@uea.ac.uk, shun.hashiyada@es.hokudai.ac.jp, ytanaka@es.hokudai.ac.jp, Malcolm.Kadodwala@glasgow.ac.uk

## Abstract

In molecular circular dichroism, different transitions give the spectrum its line shape and signs. Structured light has similarly been used to reshape the dichroism spectra of nanostructures by selecting different modes. Here we show that changing the illumination inverts the extinction dichroism spectrum of a single chiral gold nanostructure while preserving its line shape. Switching from circularly polarized light to a tightly focused vortex with opposed polarization and phase handedness reverses the on-axis dichroism across 560–830 nm. Full-field simulations show that switching the beam reverses scattering dichroism while preserving the sign of absorption dichroism. Axial spin angular momentum flux tracks the scattering reversal even as optical chirality retains its sign. Through scattering, two beams can therefore yield opposite chiroptical signatures of the same object while it continues to absorb the same handedness preferentially.

## Introduction

The sign of a chiroptical response, or optical activity, has long served as a practical label of the stereostructure of chiral materials. Under equivalent measurement conditions, opposite enantiomers exhibit equal and opposite optical rotation or circular dichroism, and a sign reversal is commonly associated with exchanging the enantiomer, changing its structure or moving between material resonances[1]. This correspondence underpins the use of light to identify and characterize chiral materials.

The conventional microscopic description of optical activity rests on electric-dipole–magnetic-dipole interference[1]. The material contribution encodes molecular stereostructure, while the electromagnetic contribution is captured by optical chirality density, a local pseudoscalar introduced by Lipkin and connected explicitly to chiral light–matter interactions by Tang and Cohen[2–4]. Circularly polarized light (CPL), which carries spin angular momentum (SAM), provides the reference for this description[3,4]. Strategies for enhancing intrinsically weak chiroptical signals have consequently focused on engineering optical chirality, particularly through nanophotonic structures that concentrate it into localized regions[5]. This superchiral-field paradigm has driven sensitive chiral detection and approaches to light-driven chemical asymmetry, making optical chirality density a central design parameter for chiral light–matter interactions[3,5]. The description was, however, formulated for absorption by dipolar molecules[3]. For nanostructures, the measured optical activity has two components: extinction dichroism combines differential scattering, a radiative response, with differential absorption, a dissipative one, and the two can partially cancel. Both arise from the same induced currents but weight them differently, so they need not share a sign or respond identically when the illumination changes. Optical chirality, a property of the incident field, does not address this partition.

Optical vortices carry orbital angular momentum (OAM), with the integer topological charge $\ell$ determining the magnitude and handedness of their phase winding[6]. Chiral structures can discriminate between opposite vortex handednesses, with pronounced responses demonstrated using higher topological charges and structures engineered to match the vortex field[7,8,9], and helical dichroism has been extended to molecular media in the hard X-ray and nonlinear optical regimes[10,11]. Circularly polarized vortices also allow the handedness of the phase gradient to be aligned with or opposed to the polarization handedness, labelled by $\sigma = \pm 1$[12,13]. Tight focusing couples these degrees of freedom and redistributes the field among transverse and longitudinal components[14–17]. Changing the relative polarization and phase handedness therefore changes both the vector field at the focus and the transport of spin angular momentum through it[13,16,18,19].

This transport is described by the axial SAM flux, the flux of axial spin angular momentum through a transverse plane[18,20,21]. Like optical chirality density, it is odd under spatial inversion and even under time reversal, satisfying the symmetry requirements of Barron’s true chirality[1,18,21]. In the conserved spin-flux description used here, however, transverse and longitudinal field contributions enter the axial flux with opposite signs, whereas for helicity-preserving focused fields they add in optical chirality density[13,18,21]. The flux can therefore change sign where optical chirality cannot.

Structured-light chiroptics has so far treated dichroism as a single observable. Vortex dichroism has been measured in transmission for chiral nanohelices[7] and twisted nanorod dimers[22], where it was attributed to spin and orbital optical chirality respectively, and modelled through absorption alone in nonlocal current-response theory[23]; vortical differential scattering has been used as a detection probe for chiral structures[8]; and position-dependent reversal of circular dichroism has been predicted for particles translated through a focused beam[24]. Structured light has also modulated the optical activity of chiral metasurfaces[25]. None of these studies resolves the scattering and absorption contributions, and whether structured light can switch one while leaving the other unchanged has not been addressed. An extended resonator comparable in size to the focal spot offers a way to test this, because the rotational symmetry of the complete illumination selects which of its modes are driven[26].

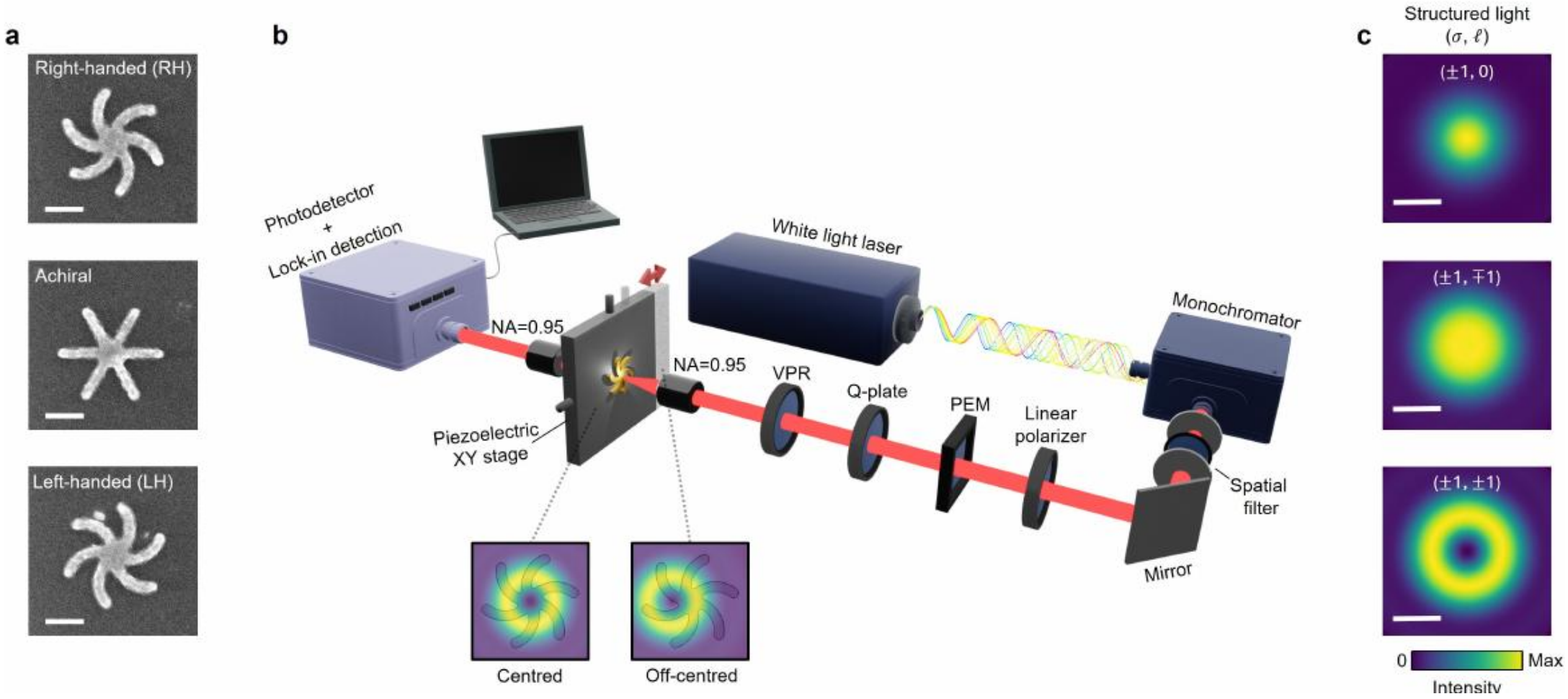

Fig. 1 | Spatially resolved dichroism measurements of individual plasmonic structures with tightly focused beams. a, SEM images of right-handed, achiral and left-handed gold shuriken nanostructures (scale bar: 200 nm). b, Schematic of the high-frequency dichroism set-up used to generate and switch the angular-momentum states[27]. c, Simulated intensity profiles of CPL, antiparallel CPL-OV and parallel CPL-OV illumination at the focal plane (scale bar: 200 nm). PEM, photoelastic modulator; VPR, variable phase retarder.

Here we show that structured light can reverse the observed optical activity of a chiral nanostructure through its scattering channel, leaving its absorptive handedness unchanged. The symmetry of a tightly focused beam determines which resonator modes, and hence which pairs of induced currents, are driven, and scattering and absorption weight the resulting current interference differently. In individual chiral gold nanostructures, a vortex with opposed polarization and phase handedness reverses the central dichroism relative to circularly polarized light over a broad spectral range, while a vortex with aligned handedness suppresses it. Full-field simulations locate the reversal in scattering, and axial SAM flux, unlike optical chirality density, acts as a descriptor of the reversal.

# Results

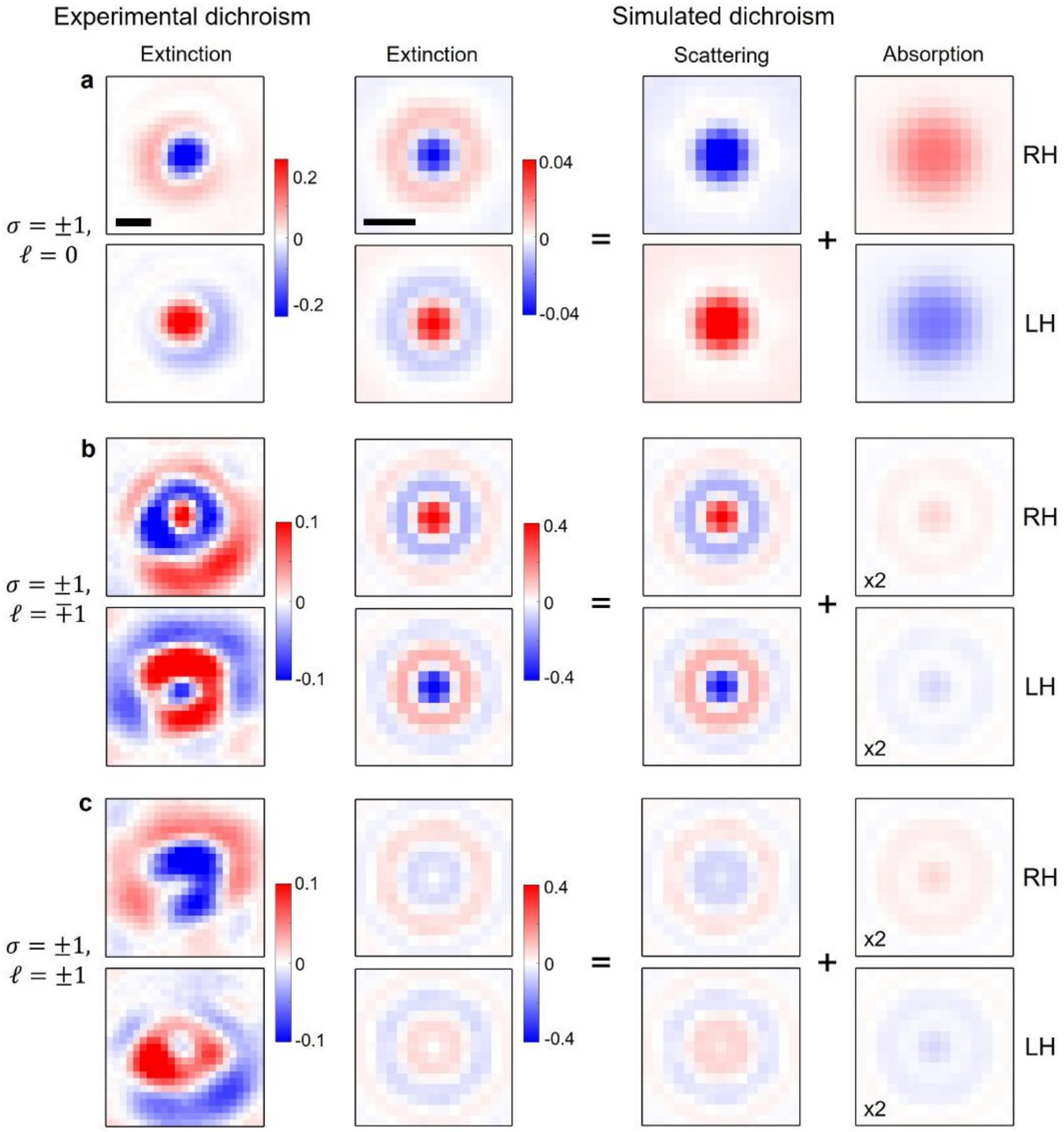

Fig. 2 | Spatially resolved experimental dichroism (extinction, $\lambda$ = 800 nm) and simulated dichroism (extinction, scattering and absorption, $\lambda$ = 700 nm) of LH and RH nanostructures under tightly focused circularly polarized beams. a, CPL $(\sigma, \ell) = (\pm 1, 0)$. b, Antiparallel CPL-OV $(\sigma, \ell) = (\pm 1, \mp 1)$. c, Parallel CPL-OV $(\sigma, \ell) = (\pm 1, \pm 1)$. The simulated absorption dichroism in b and c is magnified by ×2. Experimental and simulated maps use independent colour scales and are compared by sign and spatial topology rather than absolute magnitude. The measured and simulated responses are spectrally offset by approximately 100 nm and are compared at corresponding positions within their respective plasmonic spectral responses. Scale bars: 500 nm

## Structured illumination switches the chiroptical sign

We interrogated individual $C_6$-symmetric gold shuriken nanostructures with three classes of tightly focused beams carrying different helicity $\sigma$ and topological charge $\ell$ combinations: (1) CPL, $(\sigma, \ell) = (\pm 1, 0)$, carrying

SAM but no vortex phase at the entrance pupil; (2) antiparallel, or counter-rotating, circularly polarized optical vortices (CPL-OV), $(\sigma, \ell) = (\pm 1, \mp 1)$; and (3) parallel, or co-rotating, CPL-OV, $(\sigma, \ell) = (\pm 1, \pm 1)$. Throughout, $\sigma = +1$ and $\sigma = -1$ denote left- and right-circular polarization, respectively. We define the measured extinction dichroism by comparing the paired illumination states $(\sigma, \ell)$ and $(-\sigma, -\ell)$, which reverse both incident handedness labels[27]:

$$\text{Dichroism} = [\mathrm{I}_{\sigma,\ell} - \mathrm{I}_{-\sigma,-\ell}] \, / \, [\mathrm{I}_{\sigma,\ell} + \mathrm{I}_{-\sigma,-\ell}] \quad (1)$$

Here I is the measured transmitted intensity. Measurements were made on right-handed (RH), left-handed (LH) and achiral shuriken structures using the high-frequency modulation arrangement shown in Fig. 1[27]. The beams were focused and collected with NA = 0.95 objectives. Strong focusing produces longitudinal and cross-polarized components in addition to the incident transverse field[14–17], making the antiparallel and parallel vortices inequivalent: the antiparallel state develops a strong on-axis longitudinal field, whereas the parallel state has less on-axis dipolar field component but retains strong fields and gradients across the resonator.

The nanostructure was raster scanned through each illumination state to create two-dimensional dichroism maps at fixed wavelength (Fig. 2). Exchanging the structural enantiomer reverses the signal throughout the maps. The achiral controls show residual contrasts (Supplementary Fig. 1), which characterize background signals for that control geometry; the enantiomeric reversal supports a chiral contribution to the measured contrast.

The response depends strongly on illumination. CPL gives a strong central dichroism with a weaker outer feature. Antiparallel CPL-OV also gives a strong central response, but with the opposite sign to CPL, together with two outer rings of alternating sign. At exact beam–structure centring, parallel CPL-OV gives weak dichroism, as confirmed by the central spectra in Fig. 3c. This suppression is spatially localized: appreciable dichroism develops upon displacement, showing that the response depends on beam–structure registration as well as illumination symmetry. Away from exact centring, the two vortex beams develop similar alternating-ring patterns, and their distinction becomes less pronounced.

The transmission measurement is sensitive to both absorption and scattering and does not separate their contributions. Numerical simulations reproduce the principal centre-and-ring sign patterns and separately provide the calculated scattering and absorption responses (Fig. 2). These contributions have different spatial distributions and combine in the normalized extinction according to both their differential responses and helicity-summed cross sections. For a fixed structural enantiomer, switching from CPL to antiparallel CPL-OV reverses the central scattering dichroism, whereas the absorption dichroism retains its sign (Fig. 2).

Spectral measurements at fixed centred beam–resonator registration confirm that the switching is not a narrow spectral crossing (Fig. 3). At the structure centre, CPL and antiparallel CPL-OV give opposite dichroic signs over a broad portion of the measured 560–830 nm range where both contrasts are resolved, while the parallel state remains near zero. The same stereostructure therefore presents opposite chiroptical signs over a broad spectral interval solely because the illumination symmetry has changed. At the outer-ring positions the dichroism is weaker, consistent with reduced symmetry selectivity away from centred interaction. Achiral spectra are shown in Supplementary Fig. 2.

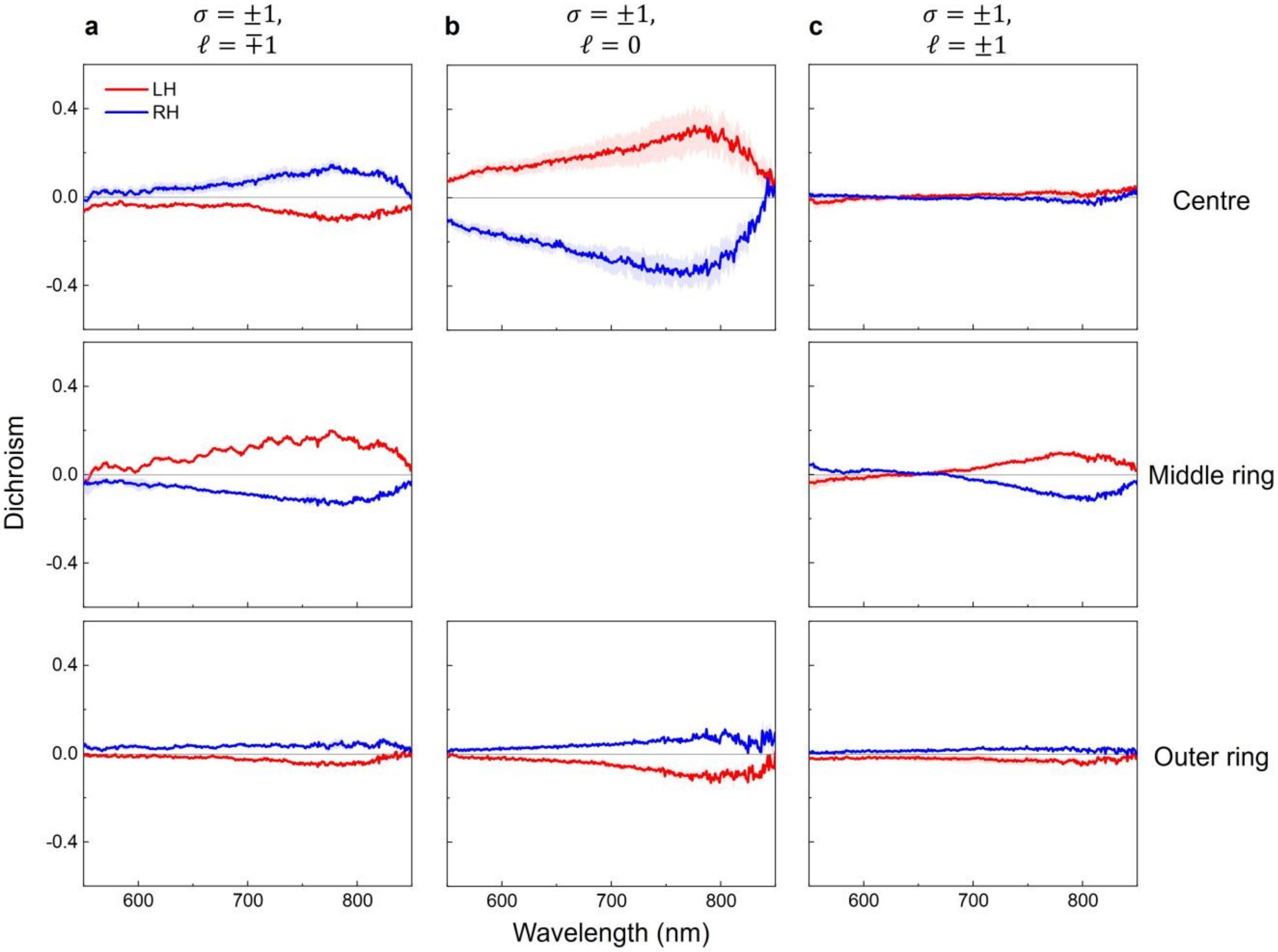

Fig. 3 | Wavelength-dependent dichroism at different beam–structure positions in LH (red) and RH (blue) nanostructures. a, Antiparallel CPL-OV $(\sigma, \ell) = (\pm 1, \mp 1)$. b, CPL $(\sigma, \ell) = (\pm 1, 0)$. c, Parallel CPL-OV $(\sigma, \ell) = (\pm 1, \pm 1)$. Rows correspond to the centre, middle-ring and outer-ring positions of Fig. 2, respectively. No middle-ring position is defined for CPL illumination, whose dichroism map contains a single outer feature. Traces are averages of three structures of each type; shaded bands show the standard error of the three measurements

## Optical chirality and symmetry-selective mode excitation

Because CPL handedness is commonly characterized by optical chirality, we first tested whether it accounts for the switching. For free-space monochromatic fields, the cycle-averaged optical chirality density (C)[3,4] is

$$C = -(\omega\varepsilon_0/2)\,\mathrm{Im}[E^* \cdot B]. \quad (2)$$

Here, $\omega$ is the angular frequency, $\varepsilon_0$ is the vacuum permittivity, and E and B are the complex electric and magnetic fields. For the calculated focal fields in air, CPL and antiparallel CPL-OV with the same incident circular polarisation $\sigma$ retain the same sign of C in the focal region considered (Supplementary Fig. 4), consistent with previous theory[28]. Their measured dichroisms nevertheless have opposite signs. Optical chirality density alone therefore does not account for the relative dichroic signs in this system.

We next considered how the rotational symmetry of the complete focused field determines which resonator modes can be excited. Tight focusing transforms a circularly polarised optical vortex into co-polarised transverse, longitudinal and cross-polarised transverse components[14–17]:

$$E_{\ell\sigma} = U_0(\rho,z)e^{i\ell\varphi}e_{\sigma} + U_1(\rho,z)e^{i(\ell+\sigma)\varphi}e_z + U_2(\rho,z)e^{i(\ell+2\sigma)\varphi}e_{-\sigma}. \quad (3)$$

Here, $\rho$, $\varphi$ and z are cylindrical coordinates, $e_{\sigma} = (e_x + i\sigma e_y)/\sqrt{2}$, and the complex amplitudes $U_n$ depend on the illumination and focusing conditions. Although the components have different scalar phase windings, they share the same total rotational character[16],

$$j = \ell + \sigma. \quad (4)$$

The $C_6$ character table (Supplementary Table 1) relates the symmetry of the electromagnetic field to the resonator modes it can excite[26,29]. Applying this correspondence to the three illumination classes gives distinct mode-selection rules. For CPL, $\ell = 0$ and $j = \pm 1$, giving a finite transverse field on axis. At exact centred registration with the $C_6$ resonator, this field addresses the $E_1$ symmetry mode. For antiparallel CPL-OV, $\ell = -\sigma$ and $j = 0$. The transverse components vanish on axis, whereas the longitudinal (z-) component has zero azimuthal winding and can remain finite (Methods).

The complete antiparallel field therefore addresses the A symmetry mode, which permits axial electric- and magnetic-dipole responses. Their excitation strengths differ: the calculated axial magnetic-dipole scattering exceeds the axial electric-dipole contribution (Supplementary Fig. 9). Both antiparallel states have $j = 0$ but retain different vectorial field structures. Their pupil polarization satisfies $e^{-i\sigma\varphi}e_{\boldsymbol{\sigma}} = (e_{\boldsymbol{\rho}} + i\sigma e_{\boldsymbol{\varphi}})/\sqrt{2}$, giving opposite relative phases between radial and azimuthal components.

For parallel CPL-OV, $\ell = \sigma$ and $j = \pm 2$. All electric-field components vanish on axis, although substantial fields and gradients remain across the finite resonator. At exact centring, this illumination addresses the $E_2$ mode. Electric and magnetic dipoles have no components in this mode and are excluded, whereas quadrupolar excitation is allowed[29,30]. The rotational compatibility of parity-odd multipole pairings within a dipole–quadrupole description is summarised in Supplementary Table 2. Appreciable higher-order scattering can coexist with weak dichroism because dichroism measures the difference between the paired illumination responses.

Figure 4 shows these illumination-dependent symmetry projections through the focused-field components and induced surface-charge distributions. Displacing the resonator from the beam axis removes the common rotational symmetry of the centred interaction and permits excitation of additional modes, including transverse dipolar responses. Translating either vortex by approximately 300 nm places its transverse ring over the structure centre and recovers an electric-dipole-dominated $E_1$ response (Supplementary Figs. 6–7); at 600 nm displacement, quadrupolar and higher-order contributions re-emerge.

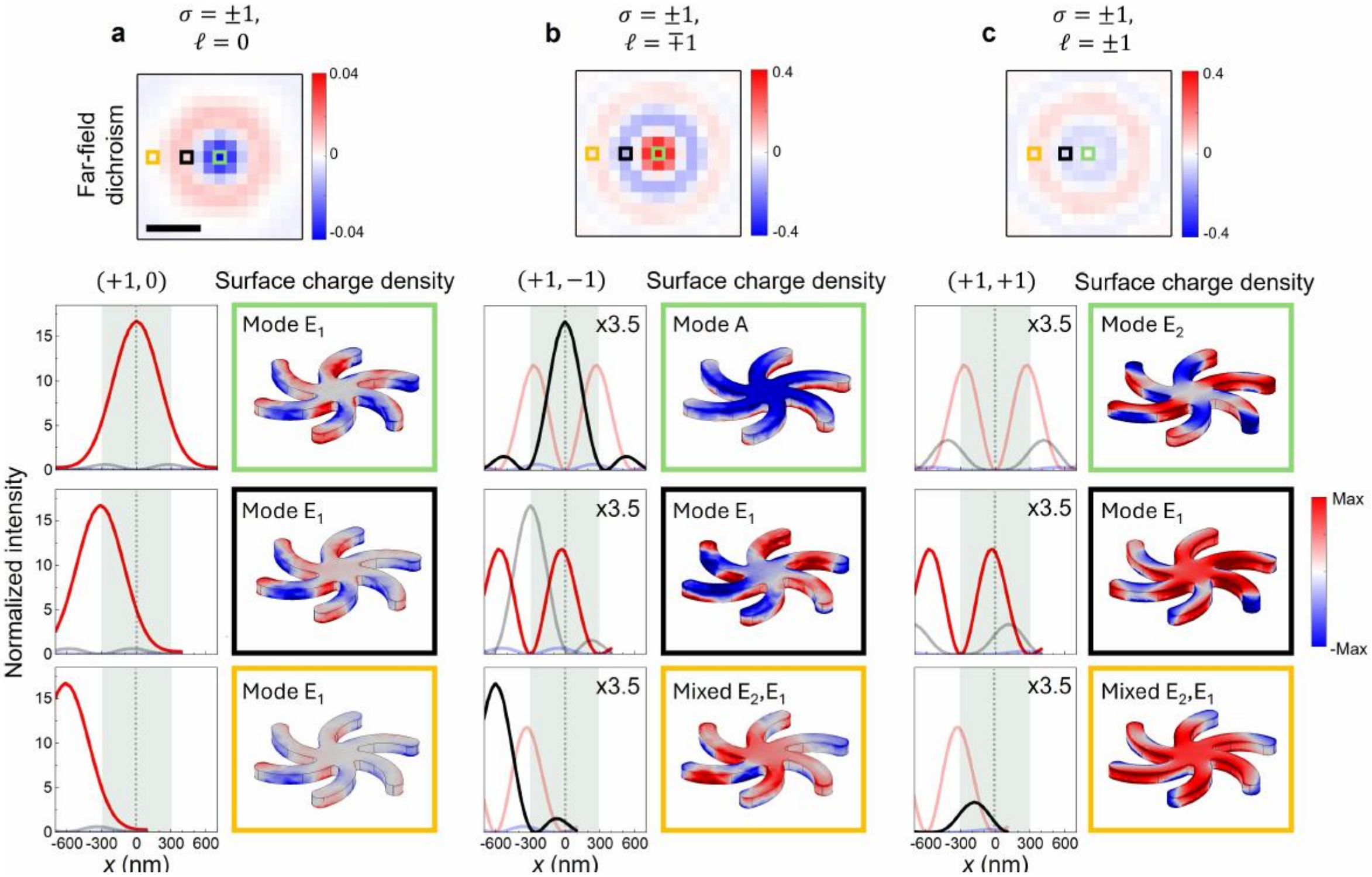

Fig. 4 | Position-dependent projection of the focused field onto resonator symmetry modes. a, CPL $(\sigma, \ell) = (+1, 0)$. b, Antiparallel CPL-OV $(\sigma, \ell) = (+1, -1)$. c, Parallel CPL-OV $(\sigma, \ell) = (+1, +1)$. Simulated far-field dichroism (scale bar: 500 nm) and surface charge density ($C/m^2$) are shown at the beam positions marked by coloured squares. Line profiles show the LCP (red), RCP (blue) and z (black) intensity components in air, normalized to a plane wave. The pale green band marks the structure diameter and the dashed line its centre. Only $\sigma = +1$ and the RH structure are shown; corresponding $\sigma = -1$ results are given in Supplementary Fig. 5.

## Multipole evidence for symmetry-selective excitation.

The multipole decomposition of the simulated scattering response supports the symmetry assignments[31–33]. Details of the multipole calculation and angular-momentum projections are given in Supplementary Section 1. Centred CPL predominantly excites transverse electric-dipole contributions, whereas antiparallel CPL-OV produces a strong axial magnetic-dipole response together with electric-quadrupole excitation (Supplementary Figs. 6–7). The angular-momentum-resolved contributions show $m = \pm 1$ for CPL, $m = 0$ for antiparallel illumination and $m = \pm 2$ quadrupolar excitation for parallel illumination, consistent with the $E_1$, A and $E_2$ modes within the multipole orders considered (Supplementary Figs. 8–10). Centred parallel illumination suppresses dipolar excitation while retaining higher-order scattering; displacement restores dipolar contributions as the strict rotational selectivity is relaxed.

## Current interference and the radiative sign reversal.

Scattering and absorption respond differently to the same change of illumination because each paired difference is an interference between two independently driven currents, and the two channels weight that interference differently. For antiparallel illumination ($j = 0$), the radial and longitudinal electric fields form one drive and the azimuthal field a circulating drive[34]. Incorporating their quadrature phase into the component definitions, the paired incident fields and the currents they induce satisfy

$$\mathbf{E}_{\pm} = \mathbf{E}_{\mathrm{rl}} \pm \mathbf{E}_{\mathrm{a}}, \qquad \mathbf{J}_{\pm} = \mathbf{J}_{\mathrm{rl}} \pm \mathbf{J}_{\mathrm{a}}, \qquad (5)$$

where $+$ and $-$ denote $(\sigma, \ell) = (+1, -1)$ and $(-1, +1)$, respectively. $\mathbf{J}_{\mathrm{rl}}$ and $\mathbf{J}_{\mathrm{a}}$ are the complex current densities induced separately by the radial–longitudinal (rl) and azimuthal (a) fields. The second relation follows from linearity of the response, which includes coupling between the arms and to the substrate.

For scattering or absorption, the time-averaged power is a quadratic functional of the current[23]. Expanding it for the paired states (Methods), the powers that each drive would produce alone cancel in the difference, leaving only the interference between the two driven currents:

$$\Delta W_X \equiv W_X^{+} - W_X^{-} = 4\,\mathrm{Re}\langle \mathbf{J}_{\mathrm{rl}},\, \Gamma_X\, \mathbf{J}_{\mathrm{a}} \rangle. \qquad (6)$$

Here $X$ denotes scattering (sca) or absorption (abs), $\Gamma_X$ is the corresponding Hermitian power operator, and the inner product is taken over the gold volume (Methods). $\Gamma_{\mathrm{abs}}$ is local and weights dissipation at each point in the metal; $\Gamma_{\mathrm{sca}}$ is an integral operator that weights coherent radiation from the whole structure into air and glass. Energy conservation gives $\Delta W_{\mathrm{ext}} = \Delta W_{\mathrm{sca}} + \Delta W_{\mathrm{abs}}$.

The interference term is purely chiral. In a mirror-symmetric resonator at centred registration, the radial–longitudinal and azimuthal drives induce currents of opposite mirror parity, their overlap vanishes, and $\Delta W_X = 0$ in every channel[1,35]. Curving the arms removes this separation. The radial–longitudinal drive moves charge along curved paths and so contributes to circulation, and the azimuthal drive contributes to radial charge motion, so both drives feed the same radiating moments. Reversing their relative sign exchanges reinforcement and cancellation within each moment. The sign of $\Delta W_X$ is set by the relative phase of the resonator’s responses to the two drives[36,37].

CPL reads the corresponding interference in the $E_1$ channel, and this interference also vanishes for a mirror-symmetric resonator (Methods). The reversal between CPL and antiparallel illumination therefore compares two distinct interferences in the same resonator: between in-plane currents driven along orthogonal directions for CPL, and between radial–longitudinal and circulating currents for the antiparallel vortex.

Because $\Gamma_{\mathrm{sca}}$ combines currents across the structure while $\Gamma_{\mathrm{abs}}$ weights them locally, the two channels need not share a sign[37]: partial cancellation within a radiating moment leaves the local dissipation of the same currents in place. Figure 2 shows the outcome for the shuriken.

## Axial spin angular momentum flux of the focused fields

Axial SAM flux provides a field-level view of these drives, because it distinguishes transverse and longitudinal contributions to spin transport, which are weighted differently by the three illumination classes. We therefore calculated the zz component of the conserved spin-flux tensor ($\Sigma_{\mathbf{zz}}$)[18,21], describing the transport of z-directed spin angular momentum through a plane normal to the optical axis. For monochromatic fields in air and the helicity-preserving focusing model used here (Methods), it takes the form

$$\Sigma_{zz} = \frac{\sigma}{2\omega Z_0} \left( |E_x|^2 + |E_y|^2 - |E_z|^2 \right). \tag{7}$$

Here, $Z_0$ is the impedance of free space, and the subscripts identify Cartesian components. The transverse and longitudinal contributions enter with opposing signs. The axial flux can therefore reverse locally where the longitudinal intensity exceeds the combined transverse intensities. By contrast, optical chirality density for these helicity-preserving fields is proportional to $\sigma$ times the total electric-field intensity[4].

Figure 5 shows the calculated focal-plane flux distributions for both handednesses of each illumination class, together with their paired-state differences (Methods).

CPL produces a strong central flux whose sign follows the incident circular polarisation. Antiparallel illumination instead produces a central region of reversed flux, surrounded by a ring of the opposite sign. The central reversal follows directly from the longitudinally dominated field identified in the symmetry analysis. Parallel illumination has an axial node and a ring-shaped flux distribution. Reversing the paired illumination states reverses the sign of these distributions.

The flux maps reproduce the relative central signs observed experimentally (Figs. 2 and 3). CPL and antiparallel illumination carry opposite on-axis fluxes and produce opposite central dichroism from a given enantiomer. Parallel illumination combines an on-axis flux node with weak central dichroism (Fig. 3c). The correspondence extends beyond the axis. The ring of positive flux surrounding the antiparallel and parallel foci coincides with the first dichroic ring in both vortex maps, with the same sign relation as at the centre. For antiparallel illumination, the central dichroic sign reverses at a radius of approximately 190 nm, matching the 180 nm radius of the flux reversal.

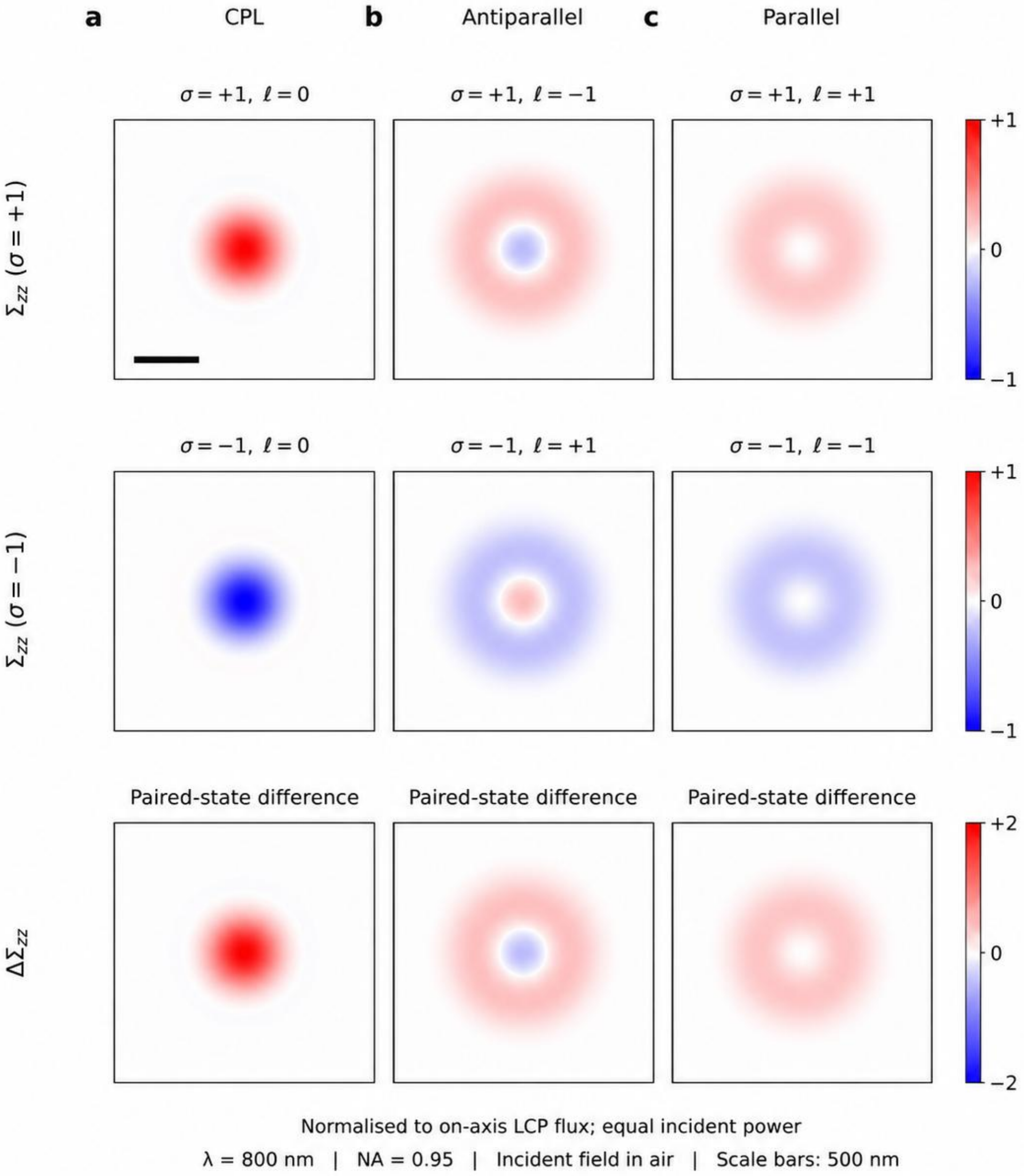

Fig. 5 | Axial spin angular momentum flux of tightly focused illumination. a, CPL. b, Antiparallel CPL-OV. c, Parallel CPL-OV. The top and middle rows show the calculated focal-plane distributions of the conserved axial spin flux, $\Sigma zz$, for $\sigma = +1$ and $\sigma = -1$, respectively, with topological charges indicated above each map. The bottom row shows the paired-state difference, $\Delta\Sigma zz = \Sigma zz(+1,\ell) - \Sigma zz(-1,-\ell)$. All values are normalised to the on-axis CPL flux for $\sigma = +1$ at equal incident power; colour scales span $\pm 1$ for individual states and $\pm 2$ for their differences. Antiparallel illumination reverses the central flux relative to CPL, whereas parallel illumination has an axial node. Calculations use ideal aplanatic focusing with a Gaussian pupil at $\lambda = 800$ nm and NA = 0.95 in air, without the nanostructure or substrate. Scale bars: 500 nm.

The incident flux maps describe a local redistribution of spin transport: regions of reversed axial flux coexist with surrounding regions of opposite sign, while the flux integrated over the entire transverse plane is unchanged between illumination classes at fixed incident helicity and power. The approximately 600-nm resonator samples this spatial distribution through its symmetry-selected modes, with absorption and scattering contributing to the measured extinction.

The decomposition of equation (5) also locates the axial spin flux. In the axisymmetric antiparallel field, the radial–longitudinal electric field is accompanied by an azimuthal magnetic field, and the azimuthal electric field by a radial–longitudinal magnetic field. Each field’s own contribution to the general flux expression (Methods) therefore vanishes, and the flux consists only of cross terms between the radial–longitudinal and azimuthal fields. The incident flux and the paired power difference are built from the same pair of drives. The flux is a property of the incident field alone; the sign of $\Delta W_X$ is set by the resonator’s response to that pair.

## Discussion

The sign of an extinction measurement on a chiral nanostructure is the balance of two channels that respond to illumination in different ways, rather than a single material property. At fixed beam–structure registration, switching from circularly polarized light to the counter-rotating vortex reverses the sign of the central extinction band while preserving its broad spectral profile (Fig. 3a,b). Full-field simulations show that the switch reverses scattering dichroism while absorption dichroism retains its sign (Fig. 2). The observed optical activity can therefore be switched without reversing the absorptive preference of the nanostructure, and its sign reflects how the illumination addresses these two channels as well as the handedness of the material.

Symmetry-selected mode excitation provides the means of controlling this balance. Because the total angular momentum of the illumination fixes which resonator mode is driven, changing the beam changes which pair of induced currents interferes: orthogonal in-plane currents of the $E_1$ mode under CPL, and radial and circulating currents of the axial A mode under the counter-rotating vortex. Radiation adds these currents coherently over the whole resonator, whereas dissipation sums them point by point, so the same change of interference can reverse the radiative preference and leave the dissipative one intact. The nanostructure is unchanged; the illumination selects which interference is read out.

Axial SAM flux connects this control to the vectorial structure of the incident field. Transverse and longitudinal intensities add in optical chirality density but enter the axial flux with opposite signs, allowing the flux to reverse where the longitudinal field dominates. Its central reversal and surrounding ring correspond to the central and first-ring reversals of the dichroic maps. Moreover, the paired field components driving the current interference are those whose cross term forms the axial flux. This correspondence makes axial SAM flux a useful beam-level descriptor for controlling dichroic scattering in this system. Optical chirality retains its sign across the switching and therefore cannot distinguish the opposite responses. The result extends the limitation of optical chirality identified for vortex dichroism[22] to the sign of the response itself, with implications for superchiral sensing and circular-dichroism measurements[3,5].

Structured illumination here switches the observed optical activity of a single stationary nanostructure by controlling its radiative contribution, while the absorptive preference is retained. The measured reversal is relative to CPL, at central registration and across a broad spectral range, and positive, negative and near-zero central dichroism are accessible at fixed wavelength through the choice of illumination. Earlier experiments showed how vortex excitation of higher-order modes reshapes the dichroism spectrum, producing changes of sign at particular wavelengths[22,25]. Position-dependent inversion has also been predicted for particles translated through a focused field[24]. Here the inversion extends across the same broad spectral feature at fixed position. Its origin in scattering explains how the measured spectrum can reverse while the structure continues to absorb the same handedness preferentially.

Illumination symmetry consequently becomes a control variable alongside geometry for tailoring optical activity. The ability to change the far-field dichroism used in chiroptical sensing while retaining the sign of the absorptive response is relevant to the relationship between optical readout, photothermal heating and chiral photochemistry. Channel-resolved measurements, combining photothermal detection of absorption with reflection-based detection of scattering, provide a route to testing this separation experimentally and to reading the radiative and dissipative responses independently at the single-nanostructure level.

## Acknowledgement

The authors acknowledge support by the EPSRC (Grant UKRI653) and Japan Society for the Promotion of Science (JSPS) KAKENHI (Grant Nos. JP24H00424 and JP22H05132 in Transformative Research Areas (A) “Chiral Materials Science Pioneered by the Helicity of Light” to Y.Y.T.; JP26K01453 and JP23K04669 to S.H.), and JSPS International Joint Research Program (JRP-LEAD with UKRI) (Grant No. JPJSJRP20241710); Japan Science and Technology Agency (JST) FOREST Program (Grant No. JPMJFR213O to Y.Y.T.) and PRESTO (Grant No. JPMJPR25J6 to S.H.); Ministry of Education, Culture, Sports, Science and Technology (MEXT), Japan, Crossover Alliance to Create the Future with People, Intelligence and Materials (Grant No. 2025Y002 to S.H.). N.W. wishes to acknowledge support from the EPSRC under grant number EP/X033015/1, as well as The Leverhulme Trust under grant number RPG-2022-335. S. M. B. wishes to acknowledge support from the Royal Society, under grant number RSRP/R/210005.The authors would like to thank the staff of James Watt Nanofabrication Centre (JWNC) for assistance in sample characterization. N.

# References

1. Barron, L. D. *Molecular Light Scattering and Optical Activity* 2nd edn (Cambridge University Press, 2004).

2. Lipkin, D. M. Existence of a new conservation law in electromagnetic theory. *J. Math. Phys.* **5**, 696–700 (1964).

3. Tang, Y. & Cohen, A. E. Optical chirality and its interaction with matter. *Phys. Rev. Lett.* **104**, 163901 (2010).

4. Bliokh, K. Y. & Nori, F. Characterizing optical chirality. *Phys. Rev. A* **83**, 021803(R) (2011).

5. Hendry, E. et al. Ultrasensitive detection and characterization of biomolecules using superchiral fields. *Nat. Nanotechnol.* **5**, 783–787 (2010).

6. Allen, L., Beijersbergen, M. W., Spreeuw, R. J. C. & Woerdman, J. P. Orbital angular momentum of light and the transformation of Laguerre-Gaussian laser modes. *Phys. Rev. A* **45**, 8185–8189 (1992).

7. Woźniak, P., De León, I., Höflich, K., Leuchs, G. & Banzer, P. Interaction of light carrying orbital angular momentum with a chiral dipolar scatterer. *Optica* **6**, 961–965 (2019).

8. Ni, J. et al. Gigantic vortical differential scattering as a monochromatic probe for multiscale chiral structures. *Proc. Natl Acad. Sci. USA* **118**, e2020055118 (2021).

9. Forbes, K. A. Twisted light and twisted matter: the photonic frontier of chirality. *Photonics Res.* **14**, B193–B208 (2026).

10. Rouxel, J. R. et al. Hard X-ray helical dichroism of disordered molecular media. *Nat. Photon.* **16**, 570–574 (2022).

11. Bégin, J.-L. et al. Nonlinear helical dichroism in chiral and achiral molecules. *Nat. Photon.* **17**, 82–88 (2023).

12. Quinteiro, G. F., Reiter, D. E. & Kuhn, T. Formulation of the twisted-light–matter interaction at the phase singularity: the twisted-light gauge. *Phys. Rev. A* **91**, 033808 (2015).

13. Forbes, K. A. & Jones, G. A. Measures of helicity and chirality of optical vortex beams. *J. Opt.* **23**, 115401 (2021).

14. Iketaki, Y., Watanabe, T., Bokor, N. & Fujii, M. Investigation of the center intensity of first- and second-order Laguerre-Gaussian beams with linear and circular polarization. *Opt. Lett.* **32**, 2357–2359 (2007).

15. Forbes, K. A. Vortex light at the nanoscale: twists, spins, and surprises. *Rep. Prog. Phys.* **89**, 016401 (2026).

16. Bliokh, K. Y., Rodríguez-Fortuño, F. J., Nori, F. & Zayats, A. V. Spin–orbit interactions of light. *Nat. Photonics* **9**, 796–808 (2015).

17. Richards, B. & Wolf, E. Electromagnetic diffraction in optical systems, II. Structure of the image field in an aplanatic system. *Proc. R. Soc. Lond. A* **253**, 358–379 (1959).

18. Bliokh, K. Y., Dressel, J. & Nori, F. Conservation of the spin and orbital angular momenta in electromagnetism. *New J. Phys.* **16**, 093037 (2014).

19. Zhao, Y., Edgar, J. S., Jeffries, G. D. M., McGloin, D. & Chiu, D. T. Spin-to-orbital angular momentum conversion in a strongly focused optical beam. *Phys. Rev. Lett.* **99**, 073901 (2007).

20. Barnett, S. M. Optical angular-momentum flux. *J. Opt. B Quantum Semiclass. Opt.* **4**, S7–S16 (2002).

21. Cameron, R. P., Barnett, S. M. & Yao, A. M. Optical helicity, optical spin and related quantities in electromagnetic theory. *New J. Phys.* **14**, 053050 (2012).

22. Hashiyada, S., Wu, A. & Tanaka, Y. Y. Unveiling orbital optical chirality through multipolar chiral light–matter interaction. *Optica* **13**, 353–361 (2026).

23. Kato, A. & Yokoshi, N. Nonlocal current-response theory of structured-light dichroism. *Phys. Rev. A* **114**, 022820 (2026).

24. Zhu, G. et al. Position-dependent plasmonic chirality of particles in tightly focused light field. *Phys. Rev. A* **110**, 023506 (2024).

25. Lalaguna, P. L. et al. Optical activity modulation in chiral metasurfaces via structured light. *Nano Lett.* **25**, 12393–12398 (2025).

26. Reich, S., Mueller, N. S. & Bubula, M. Selection rules for structured light in nanooligomers and other nanosystems. *ACS Photonics* **7**, 1537–1550 (2020).

27. Hashiyada, S. & Tanaka, Y. Y. Rapid modulation of left- and right-handed optical vortices for precise measurements of helical dichroism. *Rev. Sci. Instrum.* **95**, 053101 (2024).

28. Green, D. & Forbes, K. A. Optical chirality of vortex beams at the nanoscale. *Nanoscale* **15**, 540–552 (2023).

29. Gladyshev, S., Frizyuk, K. & Bogdanov, A. Symmetry analysis and multipole classification of eigenmodes in electromagnetic resonators for engineering their optical properties. *Phys. Rev. B* **102**, 075103 (2020).

30. Poleva, M. et al. Multipolar theory of bianisotropic response of meta-atoms. *Phys. Rev. B* **107**, L041304 (2023).

31. Alaee, R., Rockstuhl, C. & Fernandez-Corbaton, I. An electromagnetic multipole expansion beyond the long-wavelength approximation. *Opt. Commun.* **407**, 17–21 (2018).

32. Evlyukhin, A. B. & Chichkov, B. N. Multipole decompositions for directional light scattering. *Phys. Rev. B* **100**, 125415 (2019).

33. Riccardi, M., Kiselev, A., Achouri, K. & Martin, O. J. F. Multipolar expansions for scattering and optical force calculations beyond the long wavelength approximation. *Phys. Rev. B* **106**, 115428 (2022).

34. Zhan, Q. Properties of circularly polarized vortex beams. *Opt. Lett.* **31**, 867–869 (2006).

35. Zambrana-Puyalto, X., Vidal, X. & Molina-Terriza, G. Angular momentum-induced circular dichroism in non-chiral nanostructures. *Nat. Commun.* **5**, 4922 (2014).

36. Yin, X., Schäferling, M., Metzger, B. & Giessen, H. Interpreting chiral nanophotonic spectra: the plasmonic Born–Kuhn model. *Nano Lett.* **13**, 6238–6243 (2013).

37. Hopkins, B., Poddubny, A. N., Miroshnichenko, A. E. & Kivshar, Y. S. Circular dichroism induced by Fano resonances in planar chiral oligomers. *Laser Photonics Rev.* **10**, 137–146 (2016).

38. Rakić, A. D., Djurišić, A. B., Elazar, J. M. & Majewski, M. L. Optical properties of metallic films for vertical-cavity optoelectronic devices. *Appl. Opt.* **37**, 5271–5283 (1998).

39. Ghosh, G. Dispersion-equation coefficients for the refractive index and birefringence of calcite and quartz crystals. *Opt. Commun.* **163**, 95–102 (1999).

# Methods

## Sample fabrication

Shuriken-shaped gold nanostructures were fabricated on a glass substrate using electron-beam lithography and lift-off. A 38-nm-thick gold film was formed by vacuum deposition on a 2-nm chromium adhesion layer. The fabricated nano-shuriken had a measured diameter of approximately 600 nm and an arm width of approximately 70 nm.

## Experimental dichroism measurements

Dichroism measurements were performed using the home-built set-up shown in Fig. 1b. The set-up comprises a white-light laser (SuperK EVO EUL-10, NKT Photonics) and a monochromator (SpectraPro HRS-300, Princeton Instruments) used to select the wavelength. After the monochromator, the beam passes through a beam expander and spatial filter containing a first lens (f1 = 50 mm), a 50-µm pinhole and a second lens (f2 = 200 mm). It then passes through a linear polarizer, a photoelastic modulator (PEM; II/FS50, HINDS Instruments, Inc.) operating at 50 kHz, a Q-plate (ARCoptix, Inc.) and a variable phase retarder (VPR). The beam was focused onto the sample with an NA = 0.95 objective and collected in transmission with a second NA = 0.95 objective. The transmitted signal was focused onto a photomultiplier tube (H10723-20, Hamamatsu Photonics K.K.). A lock-in detector (NF Corporation, LI5655) separated the detected signal into AC and DC components, from which dichroism and extinction were obtained. The sample was mounted on a piezoelectric stage (Angstrom Technology Inc.) for spatially resolved measurements. Further details are given in ref. 27. The centred interaction was defined from the spatial dichroism/extinction maps as the position corresponding to overlap between the geometric centres of the nanostructure and beam; the same registration was then used for wavelength-dependent measurements.

The PEM, Q-plate and VPR voltages were calibrated at each wavelength. The Q-plate and VPR were operated in ON/OFF states to generate the angular-momentum beams listed in Table 1.

| $(\sigma, \ell)$ | j | Q-plate | VPR |
| --- | --- | --- | --- |
| $(\mp 1, \pm 1)$ | 0 | ON | OFF |
| $(\pm 1, 0)$ | $\pm 1$ | OFF | OFF |
| $(\pm 1, \pm 1)$ | $\pm 2$ | ON | ON |

Table 1 | Experimental conditions used to generate the angular-momentum beams.

The dichroism maps in Fig. 2 were repeated on three structures of each type to assess reproducibility. The spectra in Fig. 3 are averages of three structures of each type, and the error bands show the standard error of those three measurements.

## Numerical simulations

Numerical simulations were performed in COMSOL Multiphysics (version 6.3). To account for longitudinal fields, non-paraxial beams focused by a high-NA (0.95) lens were implemented following Richards–Wolf diffraction theory[17] and as described previously[25]. A spherical model containing a single shuriken (height = 38 nm, diameter = 600 nm) had a radius of 500 nm + $\lambda/2$ and was surrounded by a perfectly matched layer of thickness $\lambda/2$. The gold nanostructure was placed on a glass substrate; refractive indices for gold and glass were taken from refs. 38 and 39. The model is shown in Supplementary Fig. 3.

The absorption $\sigma_{abs}$ and scattering $\sigma_{sca}$ cross sections were calculated as

$$\sigma_{abs} = (1/I_0) \iiint_V Q \, dV, \quad (8)$$

$$\sigma_{sca} = (1/I_0) \iint_S S_{sca} \cdot n \, dS, \quad (9)$$

where $Q$ is the power-loss density in the nanostructure of volume $V$, $S_{sca}$ is the scattered-field Poynting vector and $n$ is the outward unit vector normal to surface $S$. $I_0$ is the incident intensity. The extinction cross section is

$$\sigma_{ext} = \sigma_{abs} + \sigma_{sca}. \quad (10)$$

## Focused-field structure

Near the optical axis, the leading allowed radial dependences of the components in equation (3) are

$$U_n(\rho,z) \propto \rho^{|\ell+n\sigma|}. \quad (11)$$

For antiparallel illumination, $\ell = -\sigma$, so the longitudinal component has zero azimuthal winding and is the only component that can remain finite on axis:

$$U_1 e^{i(\ell+\sigma)\varphi} e_z = U_1 e_z. \quad (12)$$

## Current-interference analysis

Expanding the time-averaged scattered or absorbed power for the paired states of equation (5) gives

$$W_X^{\pm} = \langle \mathbf{J}_{\pm}, \Gamma_X \mathbf{J}_{\pm} \rangle = \langle \mathbf{J}_{\mathrm{rl}}, \Gamma_X \mathbf{J}_{\mathrm{rl}} \rangle + \langle \mathbf{J}_{\mathrm{a}}, \Gamma_X \mathbf{J}_{\mathrm{a}} \rangle \pm 2 \, \mathrm{Re} \langle \mathbf{J}_{\mathrm{rl}}, \Gamma_X \mathbf{J}_{\mathrm{a}} \rangle. \quad (13)$$

The first two terms are the powers that each drive would produce alone and are identical for the two states. The third is the interference term between the two driven currents. It measures whether their contributions reinforce or cancel, and it is the only term that changes sign between the states. The paired difference therefore isolates it, giving equation (6), in which

$$\langle \mathbf{u}, \mathbf{v} \rangle = \int_{V_{\mathrm{Au}}} \mathbf{u}^* \cdot \mathbf{v} \, \mathrm{d}V \quad (14)$$

is the inner product over the gold volume $V_{\mathrm{Au}}$. Transmission records the power removed from the collected beam, so a larger loss for the $+$ state gives a negative dichroism in equation (1).

For CPL, which drives the $E_1$ channel, absorbing the quadrature phase into the $y$ component gives

$$\mathbf{E}_{\pm} = \mathbf{E}_x \pm \mathbf{E}_y, \qquad \Delta W_X = 4\,\mathrm{Re}\langle \mathbf{J}_x, \Gamma_X\,\mathbf{J}_y \rangle, \tag{15}$$

and this overlap also vanishes for a mirror-symmetric resonator.

## Axial spin angular momentum flux

For monochromatic fields in air, the zz component of the conserved spin-flux tensor is

$$\Sigma_{zz} = \frac{1}{2\omega}\,\mathrm{Im}\left[E_x H_x{}^* + E_y H_y{}^* - E_z H_z{}^*\right]. \tag{16}$$

Here, H is the complex magnetic-field amplitude, and the subscripts identify Cartesian components. For the helicity-preserving focusing model used here, $\mathrm{H} = \frac{-i\sigma\mathbf{E}}{Z_0}$, where $Z_0$ is the impedance of free space. Substituting into equation (16) gives equation (7).

Details of the focused-field calculation, numerical integration and normalization are given in Supplementary Section 4. The incident fields were calculated in air at $\lambda = 800$ nm and NA = 0.95, without the nanostructure or substrate. All beams have equal incident power, and the maps share a common normalisation to the on-axis CPL flux for $\sigma = +1$. The paired-state difference is

$$\Delta\Sigma_{zz} = \Sigma_{zz}(+1, \ell) - \Sigma_{zz}(-1, -\ell), \tag{17}$$

with $\ell = 0$, $-1$ and $+1$ for CPL, antiparallel and parallel illumination, respectively.